# Unusually Large Strontium-84 Anomalies in Differentiated Spherules as a Possible Signature of Extrasolar Materials

Eugenia Hyung[1*], Stein B. Jacobsen[1], and Abraham Loeb[2]

*corresponding author (hyung@fas.harvard.edu)

[1]Department of Earth and Planetary Sciences, Harvard University, 20 Oxford St, Cambridge, MA 02138
[2]Department of Astronomy, Harvard University, 60 Garden St, Cambridge, MA 02138

# Abstract

Evidence for materials derived from extrasolar sources can potentially be deduced by comparing isotope variations of presolar dust grains with solar system isotopic variations found in chondritic meteorites and terrestrial materials. Isotopic variations of solar system materials are limited compared to those of presolar subgrains in chondritic materials (Davis 2011; Yin et al. 2002). Potential extrasolar meteorites are likely to show isotopic variations larger than those of solar system materials, up to the range of presolar grains. We present $^{84}Sr/^{86}Sr$ isotope measurements of sub-millimeter magnetic spherules, recovered near the potential interstellar meteorite 1 (IM1, or CNEOS 2014-01-08) site in the Pacific Ocean. The measurements of this isotope ratio were made by thermal ionization mass spectrometry using a Daly detector for $^{84}Sr$. The isotope data exhibit deviations of up to ~3,692 parts per million ($\mu^{84}Sr$) from the terrestrial $^{84}Sr/^{86}Sr$ ratio, offset by ~5.6 standard deviations relative to the Earth, far exceeding the $<300$ $\mu^{84}Sr$ range of known solar system materials. As the major and trace element patterns of these spherules have been documented to exhibit elemental patterns characteristic of highly differentiated magmatic origins (Loeb et al. 2024), their source is attributed to a rocky, differentiated planetary body of unknown origin, potentially one that formed in the inner part of another planetary system.

## 1. Introduction

Most isotopic variations occurring within planetary materials may be attributed to natural phenomena causing isotope fractionation, radioactive decay, or cosmic ray bombardment breaking up nuclides and producing neutrons that are preferentially captured by isotopes with large neutron capture cross sections (Reedy & Arnold 1972). In contrast, some observed isotopic variations in elements between solar system bodies that are different from typical fractionation and radioactive decay effects are known and interpreted as due to incomplete mixing of nucleosynthetic components during the formation of the solar system. The nucleosynthetic components were formed in stellar environments such as supernova collapse or red giant stars, and their isotopic compositions are preserved in presolar grains in primitive meteorites. Bulk compositions of primitive meteorites, as opposed to leachates and presolar grains, show much smaller variations of these components, by 3–4 orders of magnitude (Davis 2011; Yin et al. 2002). Different mixing proportions of nucleosynthetic components can help distinguish extrasolar materials from solar system materials by their isotope ratios.

While many isotope systems are ripe for exploring their nucleosynthetic anomalies, the Sr isotope system emerges as a viable tool in exploring materials of possible extraterrestrial and extrasolar origins. This is as the extent of nucleosynthetic variabilities for $^{84}Sr$ among different solar system materials is well documented and known (Schneider et al. 2023). The second potential lies in the $^{87}Sr/^{86}Sr$ isotope ratios of the system, as the lowest values of the solar system, determined through basaltic achondrites (Papanastassiou & Wasserburg 1969; Hans et al. 2013), sets a second criteria through which candidate materials of extrasolar origin can be determined.

Among isotopes that are unaffected by the change of abundances during radioactive decay and fractionation processes under terrestrial environments is $^{84}Sr$, known to be a *p*-process product, a process that is distinct from the formation of other isotopes of Sr, which include $^{86}Sr$ (*s*-process), $^{87}Sr$ (an *s*-process and radioactive decay product) and $^{88}Sr$ (*s*- and *r*-process). Observations of $^{84}Sr/^{86}Sr$ isotope ratios in different solar system materials are uniform for the Earth and exhibit small variabilities among the rocky inner solar system materials. The variations are typically reported as $\mu^{84}Sr$ (parts per million or ppm deviations from a standard). The variations among inner solar system bodies range from –1 (average measurement of lunar samples; Schneider et al. 2023) to 12 ppm (average of martian samples) encompassing Mars, Vesta, the Moon, angrites, and enstatite and ordinary chondrites (Schneider et al. 2023). Materials attributed to outer solar system origins beyond the asteroid belt, such as the varying classes of carbonaceous chondrites (Budde et al. 2016), are greater in their variability of $^{84}Sr/^{86}Sr$ isotope ratios compared to inner solar system materials when measured in bulk, although still limited in their deviations, amounting to 78 ppm on average ($2\sigma_{SD} = \pm 37$ ppm) (Schneider et al. 2023).

Detecting such small isotope variabilities is possible due to advances in mass spectrometry. However, the Thermal Ionization Mass Spectrometer (TIMS) that is used for such high precision measurements (Fukai & Yokoyama 2019; Schneider et al. 2023) typically requires (Hyung et al. 2025a) relatively large amounts of material (Sr > 500 ng; Schneider & Kleine 2024) for the large signal intensities required for the most precise $^{84}Sr$ measurements (~±10 ppm). High precision isotope measurements are a challenge for materials with limited material availability, such as the spherules investigated in this study. Performing measurements on the smaller amounts of Sr (~1 ng) available in the IM1 D-type spherules is, as we will show, possible with $1\sigma$ uncertainties of about 500 ppm.

## 2. Materials and Methods

We explored Sr isotope variability among a variety of small spherules whose diameters were under 1 mm, collected from the IM1 expedition (Loeb et al. 2024) and previously documented and classified to be undifferentiated (“cosmic”; Folco & Cordier 2015; Loeb et al. 2024) and differentiated (“D-type”; Hyung et al. 2025a; Loeb et al. 2024) according to their major element compositions, trace element abundance patterns indicative of their degree of differentiation through magmatic processes (Loeb et al. 2024). This included S10, which was previously classified to be a D-type “BeLaU” spherule based on its elemental abundance pattern (Loeb et al. 2024), and IS17M–15, a D-type spherule characterized to be classified as scoriaceous (Hyung et al. 2025a) due to its morphology. “BeLaU”-type spherules are categorized according to their elemental abundance patterns (Loeb et al. 2024). The D-type spherules that were specifically studied for their morphology were characterized for their likelihood of possible extraterrestrial origins, where the scoriaceous D-type category was proposed to be of one possible group with such samples (Hyung et al. 2025a). Major and trace element patterns demonstrate enrichment of geochemically incompatible elements, which tend to concentrate in melts, through magmatic processes involving melting and crystallization. These two types of materials were measured for their $^{84}Sr/^{86}Sr$ isotope ratios initially using the Faraday cups (the main detectors on the TIMS) by ionizing ng-level loads with a small amount of $H_3PO_4$ as an activator and using the ATONA amplifier. The ATONA amplifier background noise performance is reported to be comparable to $10^{13}$ to $10^{14}$ $\Omega$ resistors at 10 second integration levels (Cox et al. 2020). Since $^{84}Sr$ only makes up ~0.56% of the Sr abundance, the Daly detector, a single ion counting channel detector with lower background (a few counts per minute) than the Faraday detectors, was used measure $^{84}Sr$ while the other Sr isotopes were measured with Faraday detectors.

## 3. Results

### Resolvable $^{84}Sr$ isotopic variability detected in the small spherules

Measurements on the IM1 samples yielded results with resolvable $^{84}Sr/^{86}Sr$ anomalies that far exceed those observed within known solar system materials. These are at the level of 3692 ppm ($\mu$-units) for S10 (n=3) and 3094 $\mu$-units for sample IS17M–15 (n=1) from the terrestrial strontium standard SRM 987 (two standard deviations, $2\sigma_{SD} = \pm 1740, \pm 1224, \pm 1311$ for sessions 1, 2, and 3, respectively; two standard errors, $2\sigma_{SE} = \pm 525, \pm 316, \pm 319$ for sessions 1, 2, and 3, respectively). The samples were measured together with K1714, a terrestrial trachyandesite of the Oslo Rift, Norway enriched in incompatible elements (Hyung & Jacobsen 2020) (**Figure 1; Appendix Table 2**) and BCR-2, a geostandard, both chosen as terrestrial analogues. The largest $^{84}Sr/^{86}Sr$ deviations from the terrestrial reference point for solar system materials is observed from Allende CAIs (calcium-aluminum-rich inclusions) (**Figure 2**). For the IM1 samples, the degree of deviation from the Earth exceeds all known solar system materials by a factor of 10.

## 4. The combined degree of $^{84}Sr$ anomalies and differentiated nature of the materials pointing to an extrasolar origin

Graphite grains from the Murchison meteorite hosting presolar grains have been measured for their $^{84}Sr$ isotopes signatures with enrichments far exceeding solar abundances, on the order of 88.7–293% ($2\sigma_{SE}$ = 75–256%, respectively) (Pal et al. 2025) (**Figure 2**). The formation of $^{84}Sr$ through the *p*-process is thought to involve core collapse supernovae (Pal et al. 2025; Rauscher et al. 2002) or originate from Type Ia supernovae (Travaglio et al. 2011). The ~3,733 $\mu$-unit excess in $^{84}Sr/^{86}Sr$ isotope deviations demonstrated in the samples of this study indicates origins from an environment with $^{84}Sr/^{86}Sr$ ratios beyond what is suggested to be due to planetary variability from incomplete mixing of our solar system (Fukai & Yokoyama 2019), one that preceded planetary accretion and subsequent differentiation (Fukai & Yokoyama 2019), possibly due to the presence of Type Ia or core collapse supernovae nearby. While CAIs, which are thought to originate from the inner solar system, exhibit the most extreme $\mu^{84}Sr$ variabilities observed among solar system materials at 287 ppm (Charlier et al. 2019) (**Figure 2**), the limited range of $\mu^{84}Sr$ anomalies among inner solar system materials suggest that the degree to which such CAIs would have affected $\mu^{84}Sr$ signatures of solar system bodies was likely limited.

What distinguishes the anomalous $^{84}Sr$ isotope signature of the materials measured in this study from those of the presolar carrier grains found in chondrites (Charlier et al. 2021; Pal et al. 2025) is the lack of a primitive (undifferentiated) signature in their chemical composition and the presence and degree of differentiation indicated through their elemental abundances and patterns (Loeb et al. 2024). The range of chondritic Mg/Fe ratios (as a proxy for the degree of differentiation of planetary materials) which include carbonaceous, ordinary, and enstatite chondrites, exhibit Mg/Fe molar ratios of 0.89–1.36 (Anders & Grevesse 1989). In contrast, the spherules in this study, which were measured for their elemental patterns in addition to $^{84}Sr/^{86}Sr$ measurements, demonstrate a highly differentiated signature in their Mg/Fe ratios exhibiting values between 0.012–0.044. Fingerprints of magmatic differentiation are present in the decreasing order of abundances from the most to least incompatible elements (Loeb et al. 2024) as melting and crystallization are the processes through which all elements redistribute themselves according to this principle.

It is yet unclear whether $\mu^{84}Sr$ isotope anomalies are ubiquitous throughout the class of “BeLaU” samples noted for their unusual elemental patterns distinct from known solar system materials (Hyung et al. 2025b; Loeb et al. 2024) or the spherules broadly extending to the D-type class of spherules. However, $\mu^{84}Sr$ isotope anomalies, where present, unequivocally distinguish samples from a terrestrial origin, due to the fact that such isotope anomalies are developed through stellar processes preceding planetary differentiation. These materials are noted to originate from a stellar environment that generated $\mu^{84}Sr$ anomalies at a magnitude only observed among presolar grains in undifferentiated meteorites rather than in bulk samples. The highly differentiated nature of these materials suggests the presence of these anomalies at abundances be preserved throughout planetary differentiation, rather than as carrier grains. The combination of an extraterrestrial $\mu^{84}Sr$ signature far exceeding those of other differentiated, rocky materials with inner solar system origin suggest that these differentiated materials are extrasolar in origin.

Modeled chemical evolution of stable isotopes from H up to Zn suggest that galactic evolution of elemental abundances and elemental abundance ratios of Fe/O and Fe/Mg remain relatively constant throughout Type II supernova stellar evolution within a fraction of a log unit corroborated by observations from dwarfs and giants (Timmes et al. 1995). Exoplanets mapped according to their mass to size ratios using extensions of Earth’s density profile of the mantle at high pressures using equation of state calculations support the presence of exoplanets with mantles composed of silicates (Zeng et al. 2016). Extrasolar planetary bodies that have undergone differentiation to consist of a core and a rocky mantle may be presumed to consist of major elements such as Si, Mg, O, and Fe similarly to the Earth. While Si, Mg, O, and Fe contents form the bulk of the elemental abundance of these spherules (>85.3% by weight), rare earth elements (REE) patterns, a proxy for minerals involved in melting processes at different pressure conditions, exhibit flat patterns, particularly for the heavy REE (**Figure 24a** in Loeb et al. 2024), indicating the lack of involvement of garnet, a high-pressure mineral that forms in the abundance of Mg, Fe, Si, and O but at planetary depths (>2.8 GPa with a pyrolite mantle composition (Wood et al. 2013). Provided that the refractory elemental abundance patterns of primitive material, such as for REE, could be considered analogous to those of our solar system, this would suggest that magmatic differentiation occurred in the absence of minerals that form at high-pressure conditions. The lack of an imprint from a mineral that is characteristic of high-pressure differentiation suggests size limitations to the planetary source of these materials, or a surface- or shallow origin.

Unlike chondrites that host carrier grains (Charlier et al. 2021; Pal et al. 2025), the extreme $^{84}Sr/^{86}Sr$ variability observed in the spherules are unlikely to have harbored carrier grains due to the high degree of differentiation suggested in the elemental patterns. The elemental patterns have been noted to resemble similarity to lunar KREEP (Loeb et al., 2024) in their enrichment in incompatible elements, a late-stage magma ocean component. They are distinct from minerals such as those observed in chondrules (Jacquet et al. 2012) and primitive achondrites (Gardner-Vandy et al. 2012), whose incompatible element enrichments (such as Ba, Th, and U) tend to be depleted in comparison to reference materials such as the bulk silicate Earth, rather than enriched. They are also enriched in Cr, Ni, and Mg in comparison. The degree of incompatible element enrichment suggesting a high degree of magmatic differentiation indicates that the materials have evolved beyond their primitive composition where carrier grains hosting nucleosynthetic variability would have been incorporated thoroughly into planetary reservoirs, melted and homogenized to produce a resolvable $\mu^{84}Sr$ anomaly on fully differentiated planetary material. The spherules are thought to have been derived from a bulk reservoir uniform in $^{84}Sr/^{86}Sr$ isotopes similar to a planetary body such as the Earth, having evolved from a distinct planetary nebula that hosted an excess of *p*-process isotopes.

The combination of the $^{84}Sr/^{86}Sr$ values of the spherules exceeding current solar system limits, as well as the differentiated nature of the elemental patterns distinct from primitive compositions, suggests the origins of these materials to be outside of the solar system. The elemental abundance patterns suggest that the unusual $^{84}Sr/^{86}Sr$ isotope deviations can be attributed to a rocky body that was generated under inner exoplanetary system conditions, through which rocky planets are accreted and subsequently differentiate. The inference of an inner exoplanetary system origin for the spherules distinct from our own solar system suggests that the material originated through a mechanism involving the delivery of extrasolar meteorites, possibly through ejections of planetary debris from tidal disruption of rocky planets by the abundant population of M dwarf stars (Loeb & Macleod 2024).

Isotopic $^{84}Sr$ abundance limits for the solar system have been defined by what has been measured thus far, but the limits on exoplanetary materials are unclear. The materials identified to have $^{84}Sr$ isotope anomalies observed in these differentiated, nonchondritic materials are far greater in magnitude in their anomalies than seen for solar system materials, and distinct from terrestrial materials at $5.6\sigma_{SD}$ and $4.5\sigma_{SD}$ for S10 and IS17M-15, respectively, suggesting extrasolar origins, to the extent no suitable reservoir of solar system origin is established. These materials are much larger in size and abundance in comparison to extrasolar material that was previously recovered in presolar dust grains and gas (Charlier et al. 2021; Pal et al. 2025; Podosek et al. 2004). Hence, the data from this study (**Figure 2**) provides evidence for differentiated materials from molten rock of possible extrasolar origins. The spherules represent the first observation of highly anomalous $\mu^{84}Sr$ values in differentiated materials.

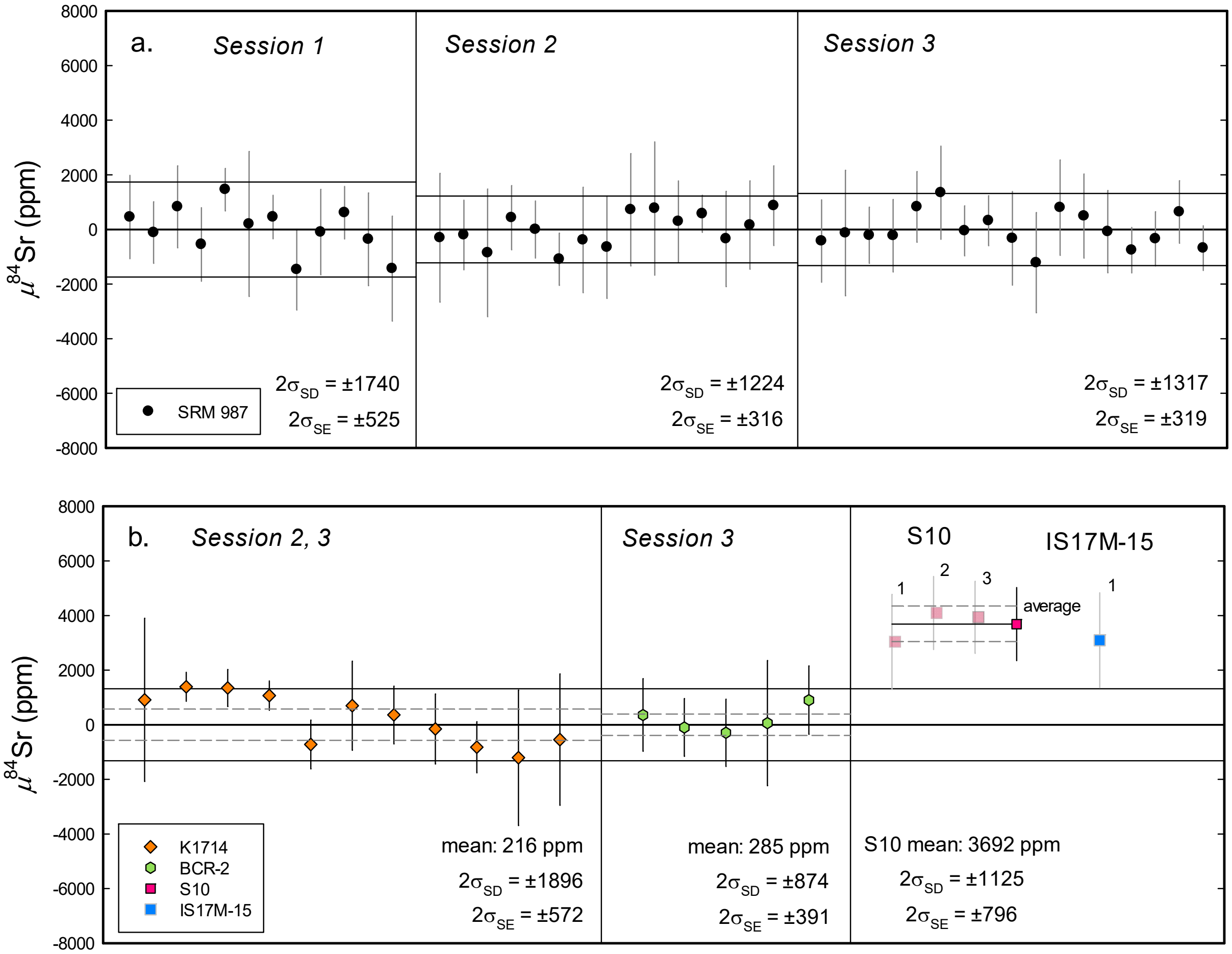

**Figure 1. a**. Measurements of the NIST SRM 987 Sr standard across three measurement sessions, giving both the 2 standard deviation of the distribution ($2\sigma_{SD}$) and the standard error of the mean ($2\sigma_{SE}$), the uncertainty of the mean value. **b**. Measurements of a terrestrial trachyandesite K1714, and BCR-2, a geo-standard and compared with results for two D-type spherules (S10 and IS17M-15) collected near the IM1 site, across the same three measurement sessions. The error bars represent the $\pm 2\sigma_{SE}$ internal errors for the individual measurements, except for the measurements of S10 (n=3) and IS17M-15 (n=1) where the $\pm 2\sigma_{SD}$ external errors of their corresponding sessions (numbered) are applied. The bands represent the $\pm 2\sigma_{SD}$ for each of the sessions. The $\pm 2\sigma_{SD}$ external error for session 3 is applied to the average of the S10 sample measurements. Solid lines represent $2\sigma_{SD}$ deviations from 0, and dashed lines represent $2\sigma_{SE}$ deviations from 0.

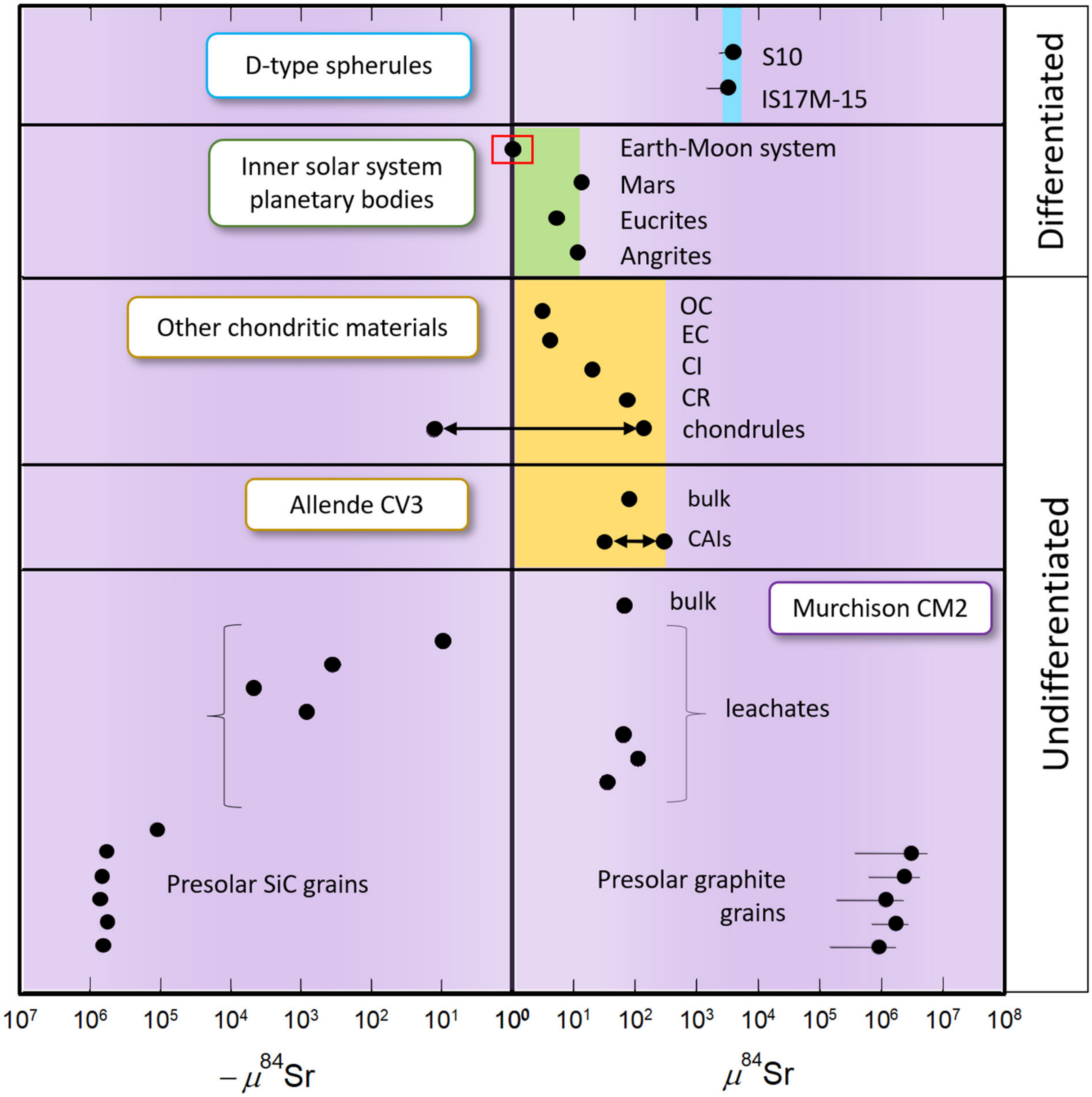

**Figure 2.** (Left) Negative $\mu^{84}Sr$ values detected in Murchison meteorite leachates (Yokoyama et al. 2015) and presolar SiC grains (Podosek et al. 2004), depicted in log-scale (in negative $\mu$–units). (Right) Comparison of $\mu^{84}Sr$ isotope measurements of presolar graphite grains (Pal et al. 2025), a range of $\mu^{84}Sr$ signatures observed in Allende CAIs (Charlier et al. 2019), bulk measurements of carbonaceous (CI, CR, CM), enstatite (EC), and ordinary (OC) chondrites, Al-rich chondrules (Masuda et al. 2026) and a range of differentiated planetary materials from within the solar system (Schneider et al. 2023), plotted alongside D-type spherules from the IM1-site (Loeb et al. 2024, Hyung et al. 2025a) that exhibit $^{84}Sr$ isotope deviations from other solar system materials. The $\mu^{84}Sr$ values for the presolar graphite grains have been recalculated to be consistent with internally normalized data. The $2\sigma$ error bars are indicated for the Murchison presolar graphite grains and samples S10 and IS17M-15 and are plotted equidistantly on either side of the data points, but are distorted due to the log-scale.

## Acknowledgements

The work of E.H. was supported by the Laukien-Oumuamua Fellowship of the Galileo Project.

## Appendix

### A. 1. Technical Methods

Samples were dissolved in a mixture of HF and $HNO_3$, dried down, and then redissolved in a mixture of aqua regia to water at a 4:1 ratio. A small fraction of the dissolved sample was extracted and processed through cation exchange chemistry using AG50W-8X 100-200 mesh resin (Hyung & Tissot 2021), calibrated using 1.5 M HCl and 4.0 M HCl as eluents in microcolumns with an internal diameter of 1 mm and a resin height of 1.5 cm. The Sr separation procedure modified from typical separation methods involving HCl as an eluent and cation exchange resin (Hyung & Tissot 2021). All samples and standards were processed at the cosmochemistry laboratory at Harvard University with new beakers and ion exchange columns that had never been used with $^{84}Sr$ spike. From this process, ~ng-loads of Sr was aliquoted with 1 µL of 2N $HNO_3$ and loaded onto individual Ta ribbons using 1 µL of 0.5 N $H_3PO_4$ as an activator. The load sizes of standards were calibrated to be measured at the same ion beam intensities and the same length of time due to the low quantities of Sr extracted from the samples. Thus, the standard measurements are comparable to the sample measurements.

Measurements were performed on the Isotopx Phoenix TIMS at Harvard University using a Daly and Faraday detector set-up (**Table 1)**. Samples were preheated at relatively low temperatures compared to Sr run conditions to burn off excess Rb prior to runs when necessary. Data were collected with $^{84}Sr$ signal intensities of ~10,000 cps using the Daly detector. Other isotopes were measured with Faraday detectors. All the data are given in **Table 2**. Instrumental fractionation was corrected through exponential law using where the data were internally normalized to $^{86}Sr/^{88}Sr = 0.1194$. **Table 2** also shows that high intensity Sr isotope measurement can achieve uncertainties of $2\sigma_{SE} = \pm 9$ ppm for $^{84}Sr/^{86}Sr$, and that low intensity measurements yield isotope ratios that are consistent with the high-intensity measurements, but have larger uncertainties. Following convention, $^{84}Sr$ isotope anomalies are reported in parts per million:

$$\mu^{84}Sr = [(^{84}Sr/^{86}Sr_{sample} - {}^{84}Sr/^{86}Sr_{standard})/(^{84}Sr/^{86}Sr_{standard})] \times 1000,000$$

**Table 1.** Photo-multiplier (PM) and Faraday cup (H1, H2, H3 and H4) detectors arrangements

| | Ax | PM | H1 | H2 | H3 | H4 |
|---|---|---|---|---|---|---|
| S1 | | $^{84}Sr$ | $^{85}Rb$ | $^{86}Sr$ | $^{87}Sr$ | $^{88}Sr$ |
| S2 | $^{84}Sr$ | $^{85}Rb$ | $^{86}Sr$ | $^{87}Sr$ | $^{88}Sr$ | |

The Faraday/Daly gain was determined by measuring Sr isotope intensity in both the Daly PM and the Faraday detectors. Integration times were 10 seconds and magnet settling times were 2 seconds between sequences. Baselines were measured for 15 minutes prior to the run and subsequently applied to the run sequences. Automatic peak centering routines were run every two blocks. Each block consisted of 10 cycles. The number of cycles for each sample ranged between 100 to 300 cycles. Samples and standards were measured across two different sessions.

## A. 2. Sampling and sample descriptions

The collection history has was described in detail in Loeb et al., (2024). We have included in **Table 3** the elemental abundances for IS17M-15 and S10 (the elemental abundances for S10 was already published in Loeb et al., 2024). We show a backscattered electron image of IS17M-15, classified to be a scoriaceous D-type spherule. The morphology of S10 is not available as the sample was dissolved for analysis without imaging.

**Table 2.** Strontium isotope measurements with 2 standard error ($2\sigma_{SE}$) uncertainties.

| Sample | Session | Run no. | $^{84}Sr/^{86}Sr$ | $2\sigma_{SE}$ | $\mu^{84}Sr$ | $2\sigma_{SE}$ (ppm) | $^{87}Sr/^{86}Sr$ | $2\sigma_{SE}$ |
| --- | --- | --- | --- | --- | --- | --- | --- | --- |
| ***High intensity measurements[a]:*** | | | | | | | | |
| NIST SRM987 | | | 0.0564870 | 0.0000005 | | 9 | 0.710252 | 0.000002 |
| K1714 | | | 0.056490 | 0.000005 | | 89 | 0.704720 | 0.000030 |
| ***Low intensity measurements[b]:*** | | | | | | | | |
| NIST SRM987 | Session 1 | 1 | 0.056516 | 0.00009 | 453 | 1522 | 0.7101 | 0.0003 |
| NIST SRM987 | Session 1 | 2 | 0.056484 | 0.00006 | -111 | 1126 | 0.7101 | 0.0002 |
| NIST SRM987 | Session 1 | 3 | 0.056538 | 0.00008 | 830 | 1495 | 0.7103 | 0.0001 |
| NIST SRM987 | Session 1 | 4 | 0.056460 | 0.00008 | -547 | 1346 | 0.7102 | 0.0002 |
| NIST SRM987 | Session 1 | 5 | 0.056573 | 0.00004 | 1459 | 778 | 0.7102 | 0.0001 |
| NIST SRM987 | Session 1 | 6 | 0.056502 | 0.00015 | 200 | 2655 | 0.7100 | 0.0003 |
| NIST SRM987 | Session 1 | 7 | 0.056517 | 0.00005 | 459 | 796 | 0.7101 | 0.0001 |
| NIST SRM987 | Session 1 | 8 | 0.056408 | 0.00008 | -1471 | 1480 | 0.7099 | 0.0002 |
| NIST SRM987 | Session 1 | 9 | 0.056485 | 0.00009 | -95 | 1560 | 0.7098 | 0.0002 |
| NIST SRM987 | Session 1 | 10 | 0.056525 | 0.00005 | 616 | 957 | 0.7101 | 0.0001 |
| NIST SRM987 | Session 1 | 11 | 0.056470 | 0.00010 | -359 | 1691 | 0.7099 | 0.0003 |
| NIST SRM987 | Session 1 | 12 | 0.056410 | 0.00011 | -1434 | 1915 | 0.7097 | 0.0003 |
| NIST SRM987 | Session 1 | Average | 0.056491 | 0.00003 | 0 | 1740 ($2\sigma_{SD}$) | 0.7100 | 0.0004 |
| NIST SRM987 | Session 2 | 1 | 0.056469 | 0.00013 | -305 | 2355 | 0.7104 | 0.0003 |
| NIST SRM987 | Session 2 | 2 | 0.056474 | 0.00007 | -201 | 1275 | 0.7103 | 0.0002 |
| NIST SRM987 | Session 2 | 3 | 0.056438 | 0.00013 | -854 | 2339 | 0.7105 | 0.0003 |
| NIST SRM987 | Session 2 | 4 | 0.056510 | 0.00007 | 431 | 1177 | 0.7103 | 0.0002 |
| NIST SRM987 | Session 2 | 5 | 0.056486 | 0.00006 | 1 | 1045 | 0.7104 | 0.0007 |
| NIST SRM987 | Session 2 | 6 | 0.056424 | 0.00005 | -1090 | 959 | 0.7104 | 0.0002 |
| NIST SRM987 | Session 2 | 7 | 0.056464 | 0.00011 | -385 | 1930 | 0.7104 | 0.0002 |
| NIST SRM987 | Session 2 | 8 | 0.056449 | 0.00011 | -647 | 1878 | 0.7103 | 0.0002 |
| NIST SRM987 | Session 2 | 9 | 0.056527 | 0.00012 | 725 | 2052 | 0.7104 | 0.0002 |
| NIST SRM987 | Session 2 | 10 | 0.056529 | 0.00014 | 768 | 2441 | 0.7099 | 0.0002 |
| NIST SRM987 | Session 2 | 11 | 0.056502 | 0.00008 | 293 | 1488 | 0.7102 | 0.0002 |
| NIST SRM987 | Session 2 | 12 | 0.056518 | 0.00004 | 576 | 679 | 0.7104 | 0.0001 |
| NIST SRM987 | Session 2 | 13 | 0.056466 | 0.00010 | -346 | 1746 | 0.7103 | 0.0002 |
| NIST SRM987 | Session 2 | 14 | 0.056495 | 0.00009 | 164 | 1614 | 0.7102 | 0.0002 |
| NIST SRM987 | Session 2 | 15 | 0.056535 | 0.00008 | 870 | 1459 | 0.7103 | 0.0001 |
| NIST SRM987 | Session 2 | Average | 0.056486 | 0.00002 | 0 | 1224 ($2\sigma_{SD}$) | 0.7103 | 0.0003 |
| NIST SRM987 | Session 3 | 1 | 0.056464 | 0.00009 | -383 | 1511 | 0.7103 | 0.0001 |
| NIST SRM987 | Session 3 | 2 | 0.056481 | 0.00013 | -91 | 2302 | 0.7101 | 0.0002 |
| NIST SRM987 | Session 3 | 3 | 0.056476 | 0.00006 | -174 | 1027 | 0.7100 | 0.0001 |
| NIST SRM987 | Session 3 | 4 | 0.056475 | 0.00008 | -188 | 1328 | 0.7102 | 0.0001 |
| NIST SRM987 | Session 3 | 5 | 0.056535 | 0.00007 | 865 | 1291 | 0.7102 | 0.0001 |
| NIST SRM987 | Session 3 | 6 | 0.056564 | 0.00010 | 1386 | 1706 | 0.7103 | 0.0001 |
| NIST SRM987 | Session 3 | 7 | 0.056485 | 0.00005 | -11 | 915 | 0.7102 | 0.0001 |
| NIST SRM987 | Session 3 | 8 | 0.056506 | 0.00005 | 360 | 913 | 0.7102 | 0.0001 |
| NIST SRM987 | Session 3 | 9 | 0.056470 | 0.00010 | -288 | 1714 | 0.7101 | 0.0001 |
| NIST SRM987 | Session 3 | 10 | 0.056419 | 0.00010 | -1178 | 1826 | 0.7102 | 0.0002 |
| NIST SRM987 | Session 3 | 11 | 0.056533 | 0.00010 | 840 | 1748 | 0.7102 | 0.0001 |
| NIST SRM987 | Session 3 | 12 | 0.056516 | 0.00009 | 530 | 1538 | 0.7102 | 0.0001 |
| NIST SRM987 | Session 3 | 13 | 0.056484 | 0.00009 | -40 | 1505 | 0.7102 | 0.0001 |
| NIST SRM987 | Session 3 | 14 | 0.056445 | 0.00005 | -718 | 836 | 0.7103 | 0.0001 |
| NIST SRM987 | Session 3 | 15 | 0.056469 | 0.00006 | -304 | 993 | 0.7102 | 0.0001 |
| NIST SRM987 | Session 3 | 16 | 0.056524 | 0.00006 | 681 | 1148 | 0.7103 | 0.0001 |
| NIST SRM987 | Session 3 | 17 | 0.056449 | 0.00005 | -645 | 817 | 0.7101 | 0.0001 |
| NIST SRM987 | Session 3 | Average | 0.056488 | 0.00002 | 0 | 1317 ($2\sigma_{SD}$) | 0.7102 | 0.00003 |
| K1714 | Session 2 | 1 | 0.056540 | 0.00017 | 968 | 2989 | 0.7046 | 0.0003 |
| K1714 | Session 2 | 2 | 0.056567 | 0.00003 | 1446 | 529 | 0.7048 | 0.0001 |
| K1714 | Session 2 | 3 | 0.056565 | 0.00004 | 1405 | 679 | 0.7048 | 0.0003 |
| K1714 | Session 2 | 4 | 0.056549 | 0.00003 | 1125 | 536 | 0.7048 | 0.0001 |
| K1714 | Session 3 | 5 | 0.056447 | 0.00005 | -725 | 895 | 0.7048 | 0.0001 |
| K1714 | Session 3 | 6 | 0.056527 | 0.00009 | 694 | 1629 | 0.7048 | 0.0001 |
| K1714 | Session 3 | 7 | 0.056508 | 0.00006 | 356 | 1060 | 0.7048 | 0.0001 |
| K1714 | Session 3 | 8 | 0.056479 | 0.00007 | -155 | 1284 | 0.7048 | 0.0001 |
| K1714 | Session 3 | 9 | 0.056441 | 0.00005 | -828 | 935 | 0.7048 | 0.0001 |
| K1714 | Session 3 | 10 | 0.056420 | 0.00014 | -1210 | 2481 | 0.7046 | 0.0002 |
| K1714 | Session 3 | 11 | 0.056457 | 0.00014 | -547 | 2409 | 0.7049 | 0.0002 |
| BCR-2 | Session 3 | 1 | 0.056521 | 0.00007 | 592 | 1214 | 0.7050 | 0.0001 |
| BCR-2 | Session 3 | 2 | 0.056482 | 0.00006 | -102 | 1059 | 0.7049 | 0.0001 |
| BCR-2 | Session 3 | 3 | 0.056487 | 0.00010 | -21 | 1011 | 0.7049 | 0.0001 |
| BCR-2 | Session 3 | 4 | 0.056491 | 0.00013 | 59 | 1011 | 0.7052 | 0.0002 |
| BCR-2 | Session 3 | 5 | 0.056539 | 0.00007 | 898 | 1250 | 0.7049 | 0.0001 |
| S10 | Session 1 | 1 | 0.056720 | 0.00006 | 4061 | 1000 | 0.7082 | 0.0001 |
| S10 | Session 2 | 2 | 0.056660 | 0.00012 | 3090 | 2153 | 0.7085 | 0.0002 |
| S10 | Session 3 | 3 | 0.056710 | 0.00013 | 3925 | 2257 | 0.7083 | 0.0002 |
| S10 | Session 1, 2 & 3 | Average | 0.056697 | 0.00005 | 3692 | 796 | 0.7083 | 0.0003 |
| IS17M-15 | Session 1 | 1 | 0.056665 | 0.00002 | 3094 | 427 | 0.7062 | 0.0001 |

[a] All measurements using Faraday cups obtaining $^{88}Sr$ = 20 Volts (relative to a $10^{11}$ ohm resistor).

[b] All measurements using a Daly detector obtaining about 10000 counts per second on $^{84}Sr$, corresponding to 29–50 millivolts $^{88}Sr$ on the Faraday (relative to a $10^{11}$ ohm resistor).

**Table 3.** Elemental abundances of IS17M-15.

| | Elemental abundances (ppm) | |
| --- | --- | --- |
| Element | IS17M-15 | S10 |
| Be | 14.0 | 14.7 |
| Na | 4995 | 13864 |
| Mg | 4126 | 2907 |
| Al | 119102 | 88610 |
| P | 1514 | 449 |
| K | 6220 | 4759 |
| Ca | 14403 | 30786 |
| Sc | 26.9 | 36.3 |
| Ti | 7899 | 5005 |
| V | 267 | 171 |
| Cr | 241 | 140 |
| Mn | 1455 | 267 |
| Fe | 75715 | 543731 |
| Co | 63.1 | 38.0 |
| Ni | 137 | 116 |
| Rb | 29.7 | 17.6 |
| Sr | 1131 | 447 |
| Y | 79.1 | 135 |
| Zr | 394 | 465 |
| Nb | 22.7 | 38.2 |
| Cs | 4.8 | 1.1 |
| Ba | 7378 | 914 |
| La | 56.4 | 66.3 |
| Ce | 133 | 128 |
| Pr | 21.5 | 14.5 |
| Nd | 85.9 | 58.2 |
| Sm | 12.5 | 12.4 |
| Eu | 3.0 | 2.7 |
| Gd | 14.2 | 15.3 |
| Tb | 2.0 | 2.7 |
| Dy | 12.2 | 17.4 |
| Ho | 2.5 | 3.8 |
| Er | 7.4 | 11.3 |
| Tm | 1.3 | 1.8 |
| Yb | 7.2 | 10.6 |
| Lu | 1.0 | 1.6 |
| Hf | 9.5 | 10.9 |
| Ta | 0.6 | 1.5 |
| Pb | 4.2 | 3.8 |
| Th | 23.6 | 14.7 |
| U | 9.7 | 5.1 |

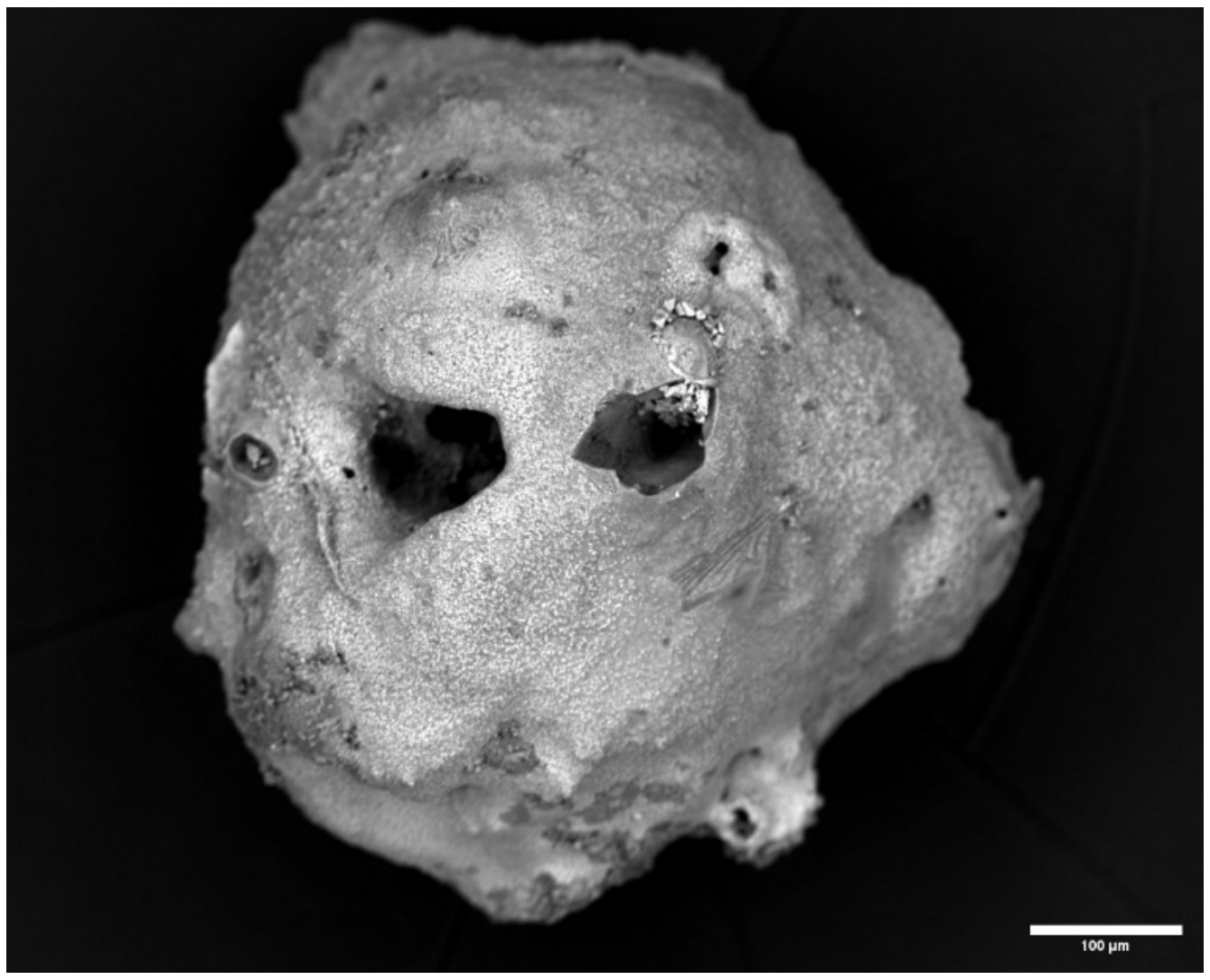

**Figure 3**. Backscattered electron image of IS17M-15, classified to be a scoriaceous D-type spherule (Hyung et al., 2025a).

# References

Anders, E., & Grevesse, N. 1989, Geochim Cosmochim Acta, 53, 197, https://doi.org/10.1016/0016-7037(89)90286-X

Budde, G., Burkhardt, C., Brennecka, G. A., et al. 2016, Earth Planet Sci Lett, 454, 293, https://doi.org/10.1016/j.epsl.2016.09.020

Charlier, B. L. A., Tissot, F. L. H., Dauphas, N., & Wilson, C. J. N. 2019, Geochim Cosmochim Acta, 265, 413, https://doi.org/10.1016/j.gca.2019.09.005

Charlier, B. L. A., Tissot, F. L. H., Vollstaedt, H., et al. 2021, Sci Adv, 7, 1, https://doi.org/10.1126/sciadv.abf6222

Cox, S. E., Hemming, S. R., & Tootell, D. 2020, Geochronology, 2, 231, https://doi.org/10.5194/gchron-2-231-2020

Davis, A. M. 2011, Proc Natl Acad Sci U S A, 108, 19142, https://doi.org/10.1073/pnas.1013483108

Folco, L., & Cordier, C. 2015, European Mineralogical Union Notes in Mineralogy, 15, 253, https://doi.org/10.1180/EMU-notes.15.9

Fukai, R., & Yokoyama, T. 2019, Astrophys J, 879, 1, https://doi.org/10.3847/1538-4357/ab0e0d

Gardner-Vandy, K. G., Lauretta, D. S., Greenwood, R. C., et al. 2012, Geochim Cosmochim Acta, 85, 142, https://doi.org/10.1016/j.gca.2012.01.014

Hans, U., Kleine, T., & Bourdon, B. 2013, Earth Planet Sci Lett, 374, 204, http://dx.doi.org/10.1016/j.epsl.2013.05.029

Hyung, E., Cherston, J., Jacobsen, S. B., & Loeb, A. A. 2025a, Chem Geol, 677, 122627, https://doi.org/10.1016/j.chemgeo.2025.122627

Hyung, E., & Jacobsen, S. B. 2020, Proceedings of the National Academy of Sciences, 117, 14738, https://doi.org/10.1073/pnas.2006950117

Hyung, E., Levy, E., Cook, L., et al. 2025b, Res Notes AAS, 9, 283, https://doi.org/10.3847/2515-5172/ae1448

Hyung, E., & Tissot, F. L. H. 2021, J Anal At Spectrom, 36, 1946, https://doi.org/10.1039/d1ja00169h

Jacquet, E., Alard, O., & Gounelle, M. 2012, Meteorit Planet Sci, 47, 1695, https://doi.org/10.1111/maps.12005

Loeb, A., Jacobsen, S. B., Tagle, R., et al. 2024, Chem Geol, 670, 122415, https://doi.org/10.1016/j.chemgeo.2024.122415

Loeb, A., & Macleod, M. 2024, Astron Astrophys, 686, A123, https://doi.org/10.1051/0004-6361/202449250

Masuda, Y., Shiraishi, Y., Yokoyama, T., et al. 2026, Geochim Cosmochim Acta, 427, 298, https://doi.org/10.1016/j.gca.2026.07.004

Pal, I., Jadhav, M., Shulaker, D. Z., et al. 2025, Astrophys J Lett, 994, L21, https://doi.org/10.3847/2041-8213/ae182f

Papanastassiou, D. A., & Wasserburg, G. J. 1969, Earth Planet Sci Lett, 5, 361, https://doi.org/10.1016/0012-821X(68)80066-4

Podosek, F. A., Prombo, C. A., Amari, S., & Lewis, R. S. 2004, Astrophys J, 605, 960, https://doi.org/10.1086/382650

Rauscher, T., Heger, A., Hoffman, R. D., & Woosley, S. E. 2002, Astrophys J, 576, 323, https://doi.org/10.1086/341728

Reedy, R. C., & Arnold, J. R. 1972, J Geophys Res, 77, 537, https://doi.org/10.1029/JA077i004p00537

Schneider, J. M., Burkhardt, C., & Kleine, T. 2023, Astrophys J Lett, 952, L25, https://doi.org/10.3847/2041-8213/ace187

Schneider, J. M., & Kleine, T. 2024, J Anal At Spectrom, 39, 1910-1918, https://doi.org/10.1039/D4JA00153B

Timmes, F. X., Woosley, S. E., & Weaver, T. A. 1995, Astrophys J Suppl Ser, 98, 617, https://doi.org/10.1086/192172

Travaglio, C., Röpke, F. K., Gallino, R., & Hillebrandt, W. 2011, Astrophys J, 739, 93, https://doi.org/10.1088/0004-637X/739/2/93

Wood, B. J., Kiseeva, E. S., & Matzen, A. K. 2013, Elements, 9, 421, https://doi.org/10.2113/gselements.9.6.421

Yin, Q., Jacobsen, S. B., & Yamashita, K. 2002, Nature, 415, 881, https://doi.org/10.1038/415881a

Yokoyama, T., Fukami, Y., Okui, W., Ito, N., & Yamazaki, H. 2015, Earth Planet Sci Lett, 416, 46, https://doi.org/10.1016/j.epsl.2015.01.040

Zeng, L., Sasselov, D. D., & Jacobsen, S. B. 2016, Astrophys J, 819, 127, https://doi.org/10.3847/0004-637X/819/2/127